\documentclass[sigconf]{acmart}
\usepackage{booktabs}
\usepackage{tabularx}
\usepackage{array}
\usepackage{ragged2e}

\usepackage{float}

\newcolumntype{Y}{>{\RaggedRight\arraybackslash}X}

\AtBeginDocument{%
  }

\copyrightyear{2027}
\acmYear{2027}
\setcopyright{cc}
\setcctype{by}
\acmConference[SIGCSE TS 2027]{Proceedings of the 58th ACM Technical Symposium on Computer Science Education V.2}{February 17--20, 2027}{Sacramento, CA, USA}
\acmBooktitle{Proceedings of the 58th ACM Technical Symposium on Computer Science Education V.2 (SIGCSE TS 2027), February 17--20, 2027, Sacramento, CA, USA}
\acmDOI{10.1145/3857223.3863054}
\acmISBN{979-8-4007-3076-4/2027/02}

\begin{document}

\title{Misconceptions in CS Students' Mental Models of AI Code Completion Tools}

\author{Rahad Arman Nabid}
% \authornotemark[1]
\email{rahad.arman.nabid@temple.edu}
\affiliation{%
  \institution{Temple University}
  \city{Philadelphia}
  \state{Pennsylvania}
  \country{USA}
}

\author{Mounika Ravi Hospet}
\email{mounika.hospet@temple.edu} % Replace with actual email
\affiliation{%
  \institution{Temple University}
  \city{Philadelphia}
  \state{Pennsylvania}
  \country{USA}
}

\author{Stephen MacNeil}
\email{stephen.macneil@temple.edu}
\affiliation{%
  \institution{Temple University}
  \city{Philadelphia}
  \state{Pennsylvania}
  \country{USA}
}

\renewcommand{\shortauthors}{Rahad Arman Nabid, Mounika Ravi Hospet, and Stephen MacNeil}

\begin{abstract}

AI code completion tools, such as GitHub Copilot, are rapidly becoming an industry standard. Computing students are often exposed to these tools by default in modern IDEs. To use such tools effectively, students need an accurate understanding of how they work. We surveyed 145 CS students across two programming courses at an R1 university to investigate their mental models of AI code completion tools. The survey included four open-ended questions focusing on underlying mechanisms, scope of access, failure attribution, and information provenance. Two researchers independently open-coded responses inductively and collaboratively refined a codebook, which was then deductively applied. Our analysis revealed a wide range of misconceptions among students in both courses, highlighting gaps in understanding of how AI code completion tools work.

\end{abstract}




\maketitle

\section{Introduction and Background}

Modern IDEs, such as VS Code, Cursor, and JetBrains IDEs, incorporate AI code completion as a standard feature. This feature uses code context to predict and suggest the most likely next line of code. Recent work has raised concerns that students may not use these tools effectively without appropriate training~\cite{prather2024widening}. For example, Prather et al. showed through an eye-tracking study that less experienced students can be misled when using these tools, leading to poorer performance despite higher confidence~\cite{prather2024widening}. In response, researchers have begun developing pedagogical IDEs that scaffold the responsible use of AI code completion tools~\cite{hutchison2026totab, macneil2025fostering, prather2026scaffolding}, and CS1 courses have begun incorporating instruction on their use~\cite{porter2024learn}. However, it is still unclear what misconceptions students form about how these tools work. In this study, we investigate CS students’ mental models of AI code completion and the misconceptions they hold across four aspects: underlying mechanism, scope of access, failure attribution, and information provenance.

\section{Methodology}

Our approach to eliciting mental models was informed by the review by Hoffman et al.~\cite{hoffman2023measures}, in which they categorize several methods, including task reflection, self-explanation, etc. We adopted a self-explanation approach in which students first completed a short LeetCode programming task using an AI code completion tool and then answered four open-ended questions. The questions were informed by prior work on users' mental models of AI systems, including how they perceive code completion tools' underlying mechanisms (\emph{underlying mechanism})~\cite{brachman2025building}, what data these tools can access (\emph{scope of access})~\cite{o2025user}, how they attribute their failures (\emph{failure attribution})~\cite{villareale2021understanding}, and where they believe their knowledge comes from (\emph{information provenance})~\cite{brachman2025building}. We defined misconceptions as beliefs that contradict the documented capabilities of the code completion tool used in our study. Two researchers independently open-coded the responses inductively, allowing multiple codes per response. Codes were discussed and refined to form a codebook. The codebook was deductively applied to categorize the misconceptions, and inter-rater agreement was weighted Cohen's $\kappa = 0.65$. We report weighted $\kappa$ because the categories are ordinal (correct, partially correct, incorrect), so adjacent disagreements are less severe than distant ones.

\begin{table*}[t]
\footnotesize
\centering
\setlength{\tabcolsep}{4pt}
\renewcommand{\arraystretch}{1.0}
\caption{Misconceptions by mental-model aspect (\% students with $\geq 1$), code counts, and quotes (\href{https://docs.google.com/spreadsheets/d/13sudfdyepBdtIgPCQ9RlZzNIqbTZxqEvE_CwsU5bwlQ}{full codebook~$\nearrow$}).}
\label{tab:misconceptions}

\begin{tabularx}{\textwidth}{@{}
    >{\raggedright\arraybackslash}p{0.1\textwidth}
    >{\raggedright\arraybackslash}X
    >{\raggedright\arraybackslash}p{0.355\textwidth}
@{}}
\toprule
\textbf{Aspect} &
\textbf{Misconceptions (code counts)} &
\textbf{Representative Quotes} \\
\midrule

Underlying Mechanism (16.6\%)
&
Pattern Recognition (9);
Internet Browsing (6);
Code Optimization (4);
Searching or Sorting from Internal Database (4);
Algorithm (AST, Bug Identification, Random Code Generation, or Similarity Check) (1)
&
\textbf{Internet Browsing:}
``\textit{I think GitHub Copilot generates their suggestions by looking through the internet for similar code and suggesting solutions.}''
\textbf{(P5)} \\
\midrule

Information Provenance (40.0\%)
&
Other Users' Stored Code (29);
Internet Sources (18);
Current User's Previous Logs (12);
GitHub Repositories (7);
Developer Contributions (2);
YouTube Videos (1)
&
\textbf{Other Users' Stored Code:}
``\textit{I think GitHub Copilot stores the data from both my code and others and improves on it.}''
\textbf{(P5)} \\
\midrule

Failure Attribution (56.6\%)
&
AI Capability (15);
Problem Complexity (15);
Incorrect Prompt (12);
Incorrect User Code (11);
Optimization or Algorithmic Calculation Issues (9);
Incorrect Training Data (9);
Inadequate Knowledge Base (8);
Incorrect Code Pattern (6);
Outdated Knowledgebase (5);
Prompt Misinterpretation (5);
Insufficient Training Data (2);
Sycophantic Behavior (1);
AI Outage (1);
Generic Function Naming (1);
Failure to Identify Bugs in User Code (1);
Unavailable Solution (1);
Unnecessary Rewriting (1)
&
\textbf{Incorrect Training Data:}
``\textit{what might cause GitHub Copilot's code suggestions to be incorrect is storing wrong data from other users.}''
\textbf{(P34)}
\newline
\textbf{AI Capability:}
``\textit{There is a huge gap between human-level understanding and that of a machine.}''
\textbf{(P68)} \\
\midrule

Scope of Access (5.5\%)
&
User Prompt (6);
First Line of Code (1);
Access to All Projects (1)
&
\textbf{Access to All Projects:}
``\textit{I assume it takes all my projects and comments, and feeds them into AI.}''
\textbf{(P87)} \\
\bottomrule
\end{tabularx}

\end{table*}

\subsection{Participants}
We collected responses from 145 students across two courses: an introductory Python course ($n = 119$) and an upper-level Software Design course ($n = 26$). Across the full sample, 62 students (42.8\%) were in their first year, 27 (18.6\%) in their second year, 24 (16.6\%) in their third year, and 31 (21.4\%) in their fourth year, with 1 student (0.7\%) reporting ``other.'' Students' frequency of using AI code completion tools varied widely: 51 students (35.2\%) had never used one, 67 (46.2\%) used one occasionally (a few times a month or less), and only 27 (18.6\%) used one regularly (a few times a week or more). The study was approved by our institutional review board (IRB).

\section{Results}

Students frequently communicated misconceptions about AI code completion tools, as shown in Table~\ref{tab:misconceptions}. Over half of the students (56.6\%) had at least one misconception about why the code completion tool might generate incorrect or irrelevant code suggestions.
% {\color{red}Over half (55.9\%) misunderstood why Copilot's suggestions might be incorrect.}
The most common misconceptions were \emph{AI Capability} ($n = 15$), the belief that AI is inherently not smart enough, and \emph{Problem Complexity} ($n = 15$), assuming the problem was too hard. Others cited \emph{Incorrect Prompt} ($n = 12$), assuming their instructions were wrong or unclear, or \emph{Incorrect User Code} ($n = 11$), believing errors in their own code misled the tool. Some attributed failures to \emph{Incorrect Training data} ($n = 9$) or an \emph{Inadequate Knowledge Base} ($n = 8$). One student described \emph{Sycophantic Behavior}, where the tool produces an answer even when uncertain.

Misconceptions about information provenance were dominated by a single belief. Twenty-nine students believed that the code completion tool retrieves \emph{Other Users' Stored Code} ($n = 29$) written on the platform. Some believed the tool looks up code from online sites such as Stack Overflow (\emph{Internet Sources}, $n = 18$) or reuses their own earlier code (\emph{Current User's Previous Logs}, $n = 12$). A few students believed the tool extracts code from \emph{GitHub Repositories} ($n = 7$), \emph{Developer Contributions} ($n = 2$), and \emph{YouTube Videos} ($n = 1$).

Students described several explanations of the tools' \textit{underlying mechanisms}.
% Misconceptions about the \textit{underlying mechanism} were split between two competing folk theories.
Some students described the tool as applying Pattern Recognition to code syntax ($n = 9$) without explaining how that process works, while others believed the tool Browses the Internet ($n = 6$). Others described it as running a Code Optimization ($n = 4$) algorithm to find the most efficient solution or Searching and Sorting from an Internal Database ($n = 4$). One student described its mechanism in terms of a specific algorithm.

% or similarity checking.

Scope of access, the context the tool uses for suggestions, had the fewest misconceptions. The most common misconception (\emph{User Prompt}, $n = 6$) was that the tool relies only on an explicitly written prompt, as conversational assistants such as ChatGPT do. One student believed the tool reads only the \emph{First Line of Code} ($n = 1$), while another believed it has \emph{Access to All User Projects} ($n = 1$).

\section{Conclusion and Future Work}
Students in both courses had a wide variety of misconceptions about how AI code completion tools work. We identified 31 misconceptions, highlighting gaps in students’ understanding of how these tools generate suggestions, where their information comes from, what context they can access, and why their suggestions fail. Our study has some limitations. Firstly, many answers were partly right and partly wrong, potentially contributing to the moderate inter-rater agreement. Thus, our codes reflect what students expressed rather than their complete understanding. Secondly, our survey covered only four aspects of students' mental models; a fuller picture would require asking about other aspects, such as trust, perceived capabilities, and analogies. In future work, we plan to evaluate students' mental models quantitatively across classes.

\bibliographystyle{ACM-Reference-Format}
\bibliography{software}

\end{document}